\documentclass[aps,prl,10pt,twocolumn,superscriptaddress,nofootinbib]{revtex4-2}
\usepackage[english]{babel}
\usepackage{graphicx}
\usepackage{tikz}
\usetikzlibrary{decorations.pathreplacing}
\usepackage{amsmath,amsfonts,amssymb,amsthm,mathtools,mathrsfs}
\usepackage{xcolor}
\usepackage[colorlinks=true,allcolors=black]{hyperref}

\newcommand{\ram}[1]{{\color{black}#1}}
\newtheorem{theorem}{Theorem}

\newtheorem{corollary}[theorem]{Corollary}

\newcommand{\caC}{\mathcal C}

\newcommand{\caL}{\mathcal L}

\newcommand{\caT}{\mathcal T}
\newcommand{\caH}{\mathcal H}
\newcommand{\caB}{\mathcal B}
\newcommand{\caO}{\mathcal O}

\newcommand{\supp}{\mathrm{supp}}
\newcommand{\bbT}{\mathbb{T}}
\newcommand{\bbZ}{\mathbb{Z}}
\newcommand{\bbR}{\mathbb{R}}
\newcommand{\bbN}{\mathbb{N}}

\begin{document}

\title{Typicality of non-integrability in spin systems}

\author{Wojciech De Roeck}
\thanks{\textcolor{black}{\href{mailto:wojciech.deroeck@kuleuven.be}{\textcolor{black}{\texttt{wojciech.deroeck@kuleuven.be}}}}}
\affiliation{{\color{black}Institute for Theoretical Physics, Department of Physics and Astronomy, KU Leuven, Celestijnenlaan 200D, B-3001 Heverlee, Belgium}}
\author{Amirali Hannani}
\thanks{\href{mailto:Amirali.Hannani@unige.ch}{\textcolor{black}{\texttt{Amirali.Hannani@unige.ch}}}}
\affiliation{{\color{black}Section of Mathematics, University of Geneva, Rue du Conseil-G\'en\'eral 7–9, 1205 Geneva, Switzerland}}
\author{Ravish Mehta}
\thanks{\textcolor{black}{\href{mailto:ravish.mehta@kuleuven.be}{\textcolor{black}{\texttt{ravish.mehta@kuleuven.be}}}}}
\affiliation{{\color{black}Institute for Theoretical Physics, Department of Physics and Astronomy, KU Leuven, Celestijnenlaan 200D, B-3001 Heverlee, Belgium}}

\date{\today}

\begin{abstract}
{\color{black}It is widely believed that generic quantum many-body systems have no nontrivial conserved quantities. We prove a version of this conjecture for translation-invariant spin systems, considering conserved quantities that are local observables or sums of translates of strictly local observables. Our main result is that if a real-analytic family of finite-range Hamiltonians contains a single member without nontrivial conserved quantities, then almost every member has this property. Combined with recent results of Shiraishi and others, this establishes non-integrability for almost all translation-invariant spin-$1/2$ chains of arbitrary fixed finite interaction range. We obtain an analogous result for finite-depth quantum circuits, exploiting an explicit example based on a fractal Clifford cellular automaton.}
\end{abstract}

\maketitle

\section{Introduction}

One of the basic tenets of statistical mechanics is that generic isolated quantum many-body systems approach thermal equilibrium~\cite{vonNeumann1929,Deutsch1991,Srednicki1994,RigolThermalization,DAlessioReview}. Understanding the microscopic origin of this loss of memory remains a central problem in many-body physics.

An obvious obstruction to thermalization is the existence of nontrivial conserved quantities~\cite{Mazur1969,Suzuki1971}, i.e.\ observables that are not the Hamiltonian itself. Integrable systems provide many examples where such additional constraints necessitate a modification of the usual statistical mechanical description, via generalized Gibbs ensembles (GGEs)~\cite{RigolGGE,GrabowskiMathieu,IlievskiGGE,EsslerFagottiQuench,BertiniGHD,CastroAlvaredoDoyonGHD,DoyonSpohnYoshimura,SpohnHydrodynamic,DoyonLecturesGHD}.

It is widely believed that such conservation laws are exceptional, in the sense that they are absent for generic choices of the interactions. Despite the central role of this belief in our understanding of thermalization, it is surprisingly difficult to substantiate mathematically. Part of the difficulty is that, even for a Hamiltonian with nearest-neighbor interactions, a conserved quantity may have a density of arbitrarily large support.

In recent years, considerable progress has been made in establishing the absence of nontrivial conserved quantities in specific models. In a pioneering work, Shiraishi proved that, under explicit conditions on the exchange couplings, a nonzero longitudinal magnetic field excludes higher local conserved charges in the XYZ chain~\cite{ShiraishiXYZ}.
Related absence results have been obtained for the mixed-field Ising
chain~\cite{ChibaIsing}, for chains with next-nearest-neighbor
interactions~\cite{ShiraishiHeisenberg,ShiraishiZigzag}, and for
Ising and XYZ models on higher-dimensional
lattices~\cite{ChibaHigherDim,ShiraishiTasaki}.
For spin-$1/2$ chains with symmetric nearest-neighbor interactions,
the integrable cases and the surviving short-range charges have been
classified~\cite{SanataniClassification,SanataniProof}.
Recent work has also developed finite-support tests for
non-integrability~\cite{HokkyoTest,FanThreeSite} and established
conditions under which a single conservation law implies an infinite
hierarchy or Yang--Baxter integrability%
~\cite{HokkyoHierarchy,ShiraishiDichotomy,SanataniBaxter}.

In this paper, we show that these model-specific results have consequences that extend far beyond the models for which they were originally established.

We consider both translation-invariant finite-range spin Hamiltonians and translation-invariant finite-depth quantum circuits. In either case, we consider local observables and sums of translates of strictly local observables. We regard multiples of the identity as trivial, as well as linear combinations of the identity and the Hamiltonian in the Hamiltonian case. For circuits, conservation means invariance under one application of the circuit. Our main result can be summarized as follows.

\par\medskip\noindent\fbox{\begin{minipage}{\dimexpr\linewidth-2\fboxsep-2\fboxrule\relax}
\textbf{If one member of a real-analytic family has no nontrivial conserved quantities, then almost every member of that family has no nontrivial conserved quantities.}
\end{minipage}}\par\medskip
\noindent Here, we assume that the parameters vary over a connected open subset of \(\mathbb R^n\), and almost every refers to Lebesgue measure.

Consider, for instance, the family of all translation-invariant spin-$1/2$ chain Hamiltonians with interactions supported on at most $m$ consecutive sites, for any fixed $m\geq 2$. This family contains the XYZ chain in a longitudinal field. A single choice of its couplings satisfying the conditions of Ref.~\cite{ShiraishiXYZ} suffices to establish non-integrability for almost every Hamiltonian in the entire family. The same argument applies if we fix these couplings and vary, say, the strength of a five-spin perturbation.

The proof rests on a finite-dimensional observation. Once the support
radius is fixed, conservation gives a finite system of linear equations
for the coefficients of the observable or its density. The existence of
a nontrivial solution is detected by the vanishing of a real-analytic
determinant. If the determinant is nonzero at one parameter value, its
zero set has Lebesgue measure zero~\cite{Mityagin}. Taking a countable
union over support radii gives a single exceptional set for all finite
radii. A related use of analyticity appears in the reconstruction of a
Hamiltonian from a single eigenstate~\cite{QiRanard}. Throughout, the
densities have strictly finite support. Quasilocal charges with tails
extending to arbitrarily large distances form a broader
class~\cite{ProsenQuasilocal,MierzejewskiCharges,IlievskiQuasilocalReview}.

For circuits, the choice of family is particularly important. Local conservation laws have been studied in integrable Trotterizations~\cite{VanicatTrotter} and in dual-unitary circuits~\cite{BertiniKosProsen2019,BertiniKosProsenSolitons,HoldenDyeCharges}. In fact, every homogeneous brickwork circuit built from a single $U(1)$-invariant two-qubit gate is integrable~\cite{ZnidaricCircuits}. What happens if we drop the symmetry constraint?

We exhibit a two-layer circuit built from a single two-qubit gate that has no nontrivial conserved quantities. Our example exploits the growth of Pauli operators under a fractal Clifford cellular automaton~\cite{GuetschowClifford,ZimborasCausal}. For related results on thermalization in Clifford dynamics, see Ref.~\cite{KapustinRadamovich}. Our theorem then gives the absence of nontrivial conserved quantities for almost every choice of the two-qubit gate.

\section{Spin systems}

At each site $j\in\bbZ^d$, we consider a copy of a
$D$-dimensional Hilbert space, denoted by $\caH_j$.
For every finite set $S\subset\bbZ^d$, we define
\[
\caH_S:=\bigotimes_{j\in S}\caH_j.
\]
If $S\subset S'$, we identify an operator $O_S$ on $\caH_S$
with $O_S\otimes 1_{S'\setminus S}$ on $\caH_{S'}$.
A local operator is an operator acting on some such finite region,
with these identifications understood. Its support $\supp(O)$
is the smallest finite set on which it can be represented.

For a local operator $O$ represented on $\caH_S$, define
the normalized trace
\[
\omega(O):=\frac{1}{D^{|S|}}\operatorname{Tr}_{\caH_S}(O).
\]
This definition is independent of the finite region used to
represent $O$.

We let $\tau_1,\ldots,\tau_d$ denote the translations of local
operators along the coordinate directions of $\bbZ^d$.
For $a=(a_1,\ldots,a_d)\in\bbZ^d$, we write
\[
\tau_a:=\tau_1^{a_1}\cdots\tau_d^{a_d}.
\]

Let $B_k\subset\bbZ^d$ be the ball centered at the origin with
radius $k$:
\[
B_k=\left\{
j\in\bbZ^d:\sum_{i=1}^d |j_i|^2\leq k^2
\right\}.
\]
We let $\caB_k$ be the real vector space of Hermitian local
operators $O$ such that
\[
\supp(O)\subset B_k,
\qquad
\omega(O)=0.
\]
In particular, $\caB_k$ is finite-dimensional.

\section{Hamiltonians}

For each $k$, let $\caC_k\subset\caB_k$ be the real vector space
spanned by elements of the form $\tau_a(A)-A$, where
$a\in\bbZ^d$ and both $A$ and $\tau_a(A)$ belong to $\caB_k$.
We define
\[
\caT_k:=\caB_k/\caC_k.
\]
{\color{black}We refer to elements of $\caT_k$ as extensive observables. We write
\[
E(O):=[O]
\]
for the extensive observable with density $O$.} {\color{black}Formally, $E(O)$ is the sum of all lattice translates of $O$. The quotient accounts for the fact that different densities can give rise to the same extensive observable.}

For $k\leq\ell$, the inclusion $\caB_k\subset\caB_\ell$
induces an injective map $\caT_k\to\caT_\ell$, and we identify
these spaces accordingly.

We call elements of $\caT_r$ Hamiltonians of interaction radius
at most $r$, and denote them by $H$. A Hamiltonian
$H\in\caT_r$ is specified by a generally nonunique density
$h\in\caB_r$, through
\[
H=E(h)=[h].
\]

For a local operator $O$, define the Liouvillian action
\[
\mathcal L_H(O)
:=
i\sum_{a\in\bbZ^d}[\tau_a(h),O].
\]
Only finitely many terms contribute, because operators with
disjoint supports commute. If $O\in\caB_k$, a contributing
translate of $h$ has its support contained in $B_{k+2r}$.
Hence
\[
\mathcal L_H:\caB_k\longrightarrow\caB_{k+2r}.
\]

This action is independent of the representative $h$. The action also commutes with translations:
\[
\mathcal L_H(\tau_a(O))
=
\tau_a\bigl(\mathcal L_H(O)\bigr).
\]
{\color{black}Consequently, it induces a well-defined map on extensive observables,}
\[
\overline{\mathcal L}_H:
\caT_k\longrightarrow\caT_{k+2r},
\qquad
\overline{\mathcal L}_H(E(n))
:=
E\bigl(\mathcal L_H(n)\bigr).
\]
Indeed, a translation difference in $\caB_k$ is mapped to a
translation difference in $\caB_{k+2r}$. Moreover,
\[
\overline{\mathcal L}_H(H)=0.
\]

\section{Definition of integrability}

Let $H\in\caT_r$ and $k>r$.
We say that $H$ is $k$-integrable if either of the following holds:
\begin{enumerate}
\item
(local conserved quantity)
There is a nonzero $O\in\caB_k$ such that
\[
\mathcal L_H(O)=0.
\]

\item
(global conserved quantity)
There is $N\in\caT_k$ such that
\[
\overline{\mathcal L}_H(N)=0
\]
and $N$ is not a multiple of $H$.
\end{enumerate}

{\color{black}The first item does not immediately imply the second, since the extensive observable $E(O)$ could vanish or be a multiple of $H$.}

\section{Result on Hamiltonians}

Our result concerns an ensemble of Hamiltonians $H(x)$,
parametrized by $x$ in an open and connected set
$\caO\subset\bbR^n$. We assume that
\[
\caO\ni x\longmapsto H(x)\in\caT_r
\]
is real-analytic, where analyticity is understood in any fixed
real basis of the finite-dimensional space $\caT_r$. \ram{Explicitly, in a fixed real basis \(T_1,\ldots,T_m\) of \(\mathcal T_r\), we write \(H(x)=\sum_{j=1}^m h_j(x)T_j\) and require each \(h_j\colon\mathcal O\to\mathbb R\) to be real-analytic. This condition is independent of the chosen basis.}

\begin{theorem}\label{thm: main}
Let $k,r\in\bbN$ with $r<k$.
Let $\caO\subset\bbR^n$ be open and connected, and let
$H:\caO\to\caT_r$ be real-analytic.
If there exists $x_*\in\caO$ such that $H(x_*)$ is not
$k$-integrable, then
\[
\{x\in\caO:H(x)\text{ is }k\text{-integrable}\}
\]
has Lebesgue measure zero.
\end{theorem}

{\color{black}All spaces and conservation maps in this statement are defined
using local operators and extensive observables on $\bbZ^d$.}
No system-size parameter enters the formulation.
Taking a countable union over support radii gives the following
corollary.

\begin{corollary}\label{cor:hamiltonians}
Fix the interaction radius $r$, and consider the real-analytic
family $H:\caO\to\caT_r$ from Theorem~\ref{thm: main}.
Suppose there exists $x_*\in\caO$ such that $H(x_*)$ is not
$k$-integrable for any integer $k>r$.
Then the set
\[
\bigl\{x\in\mathcal O:\ H(x)\text{ is \(k\)-integrable for some integer }k>r\bigr\}
\]
has Lebesgue measure zero.
\end{corollary}
This follows because a countable union of measure-zero sets has measure zero. 

Applications require a parameter value at which the relevant conservation laws are absent. We first recover a known result and then use it to treat a perturbed family.

\emph{Example 1 (A known result revisited).}
Let \(x=(J_X,J_Y,J_Z,b)\in\mathbb R^4\), and consider \(H(x)=E(h(x))\), where
\[
h(x)=J_X X_0X_1+J_Y Y_0Y_1+J_Z Z_0Z_1+bZ_0.
\]
For $J_XJ_YJ_Zb\ne0$ and $J_X\ne J_Y$, Shiraishi
excludes conserved translation sums of support length
$3\le m\le L/2$ on periodic chains~\cite{ShiraishiXYZ}.
The one- and two-site equations leave only multiples of $H$;
an outer-boundary commutator argument excludes nonzero
traceless local charges. Taking $L$ sufficiently large
therefore excludes $k$-integrability for every $k>1$.
Corollary~\ref{cor:hamiltonians} recovers a weaker conclusion
from just one such point: almost-everywhere absence on any
open connected parameter domain containing it.
This conclusion is consistent with the integrability of the zero-field XYZ chain, since the parameters with \(b=0\) form a set of measure zero in the full four-dimensional parameter space.

\medskip
\noindent\emph{Example 2 (Beyond the XYZ family).}

Let \(x\in\mathcal O=\mathbb R\) denote the strength of a five-spin perturbation, and consider \(H(x)=E(h(x))\), where
\[
h(x)=X_0X_1+2Y_0Y_1+3Z_0Z_1+Z_0
+x X_{-2}Y_{-1}Z_0X_1Z_2.
\]
This family lies in $\caT_2$, and Example~1 supplies
a witness at $x=0$. Corollary~\ref{cor:hamiltonians}
thus excludes $k$-integrability for every $k>2$ for almost
every $x$, extending the conclusion to five-spin
interactions outside the cited XYZ result.

\medskip
\medskip
\noindent\emph{Finite periodic Hamiltonians.}
On $\bbT_L^d=(\bbZ/L\bbZ)^d$, define
\[
E_L(A):=\sum_{a\in\bbT_L^d}\tau_a(A),
\qquad H_L(x):=E_L(h(x)).
\]
Fix a support radius $k>r$ and assume
\[
L>4(k+2r).
\]
At these sizes, passing to the periodic lattice preserves
the conservation equations for local operators in $\caB_k$
and for translation sums $E_L(n)$ with $n\in\caB_k$.
Theorem~\ref{thm: main} therefore gives the same
almost-everywhere absence of these conserved quantities,
apart from multiples of $H_L(x)$ among translation sums.
Under the assumptions of Corollary~\ref{cor:hamiltonians},
for almost every $x$ this absence holds simultaneously
for every support radius $k$ and every even system size
$L$ satisfying the bound.

\section{Proof of Theorem~\ref{thm: main}}
We express the two conservation conditions as zeros of determinants of finite matrices with 
real-analytic entries.

\subsection*{First item (Local conserved quantity)}
Equip $\caB_k$ and $\caB_{k+2r}$ with the scalar product
\begin{equation}\label{def: scalar product one}
\langle A|B\rangle:=\omega(AB).
\end{equation}
For the local conservation map $\mathcal L_H$ defined above,
set
\[
K_H^{\mathrm{loc}}:=\mathcal L_H^\dagger\mathcal L_H,
\qquad
P_1(x):=\det K_{H(x)}^{\mathrm{loc}}.
\]
Since $\ker K_H^{\mathrm{loc}}=\ker\mathcal L_H$, a
nonzero local conserved operator exists exactly when
$P_1(x)=0$. Only a fixed
finite set of translates contributes to the action on
$\caB_k$, so the matrix entries of $\mathcal L_{H(x)}$
are real-analytic.
Indeed, in a fixed real orthonormal basis, these entries are
real-valued, and taking the adjoint simply transposes
the matrix. Thus $\mathcal L_{H(x)}^\dagger$ and
$K_{H(x)}^{\mathrm{loc}}$ also have real-valued,
real-analytic matrix entries, and $P_1$ is a
real-valued real-analytic function. 
\subsection*{Second item (Global conserved quantity)}
Choose positive-definite inner products on $\caT_k$ and
$\caT_{k+2r}$, independent of $x$, and use the induced
conservation map $\overline{\mathcal L}_H$ defined above.
Since $r<k$, we regard $H$ as an element of $\caT_k$.
Define
\begin{equation}\label{eq: def proj}
\begin{aligned}
P_H(N)&:=\langle H|N\rangle_k H,\\
K_H^{\mathrm{glob}}
&:=\overline{\mathcal L}_H^\dagger\overline{\mathcal L}_H+P_H.
\end{aligned}
\end{equation}
Both terms are nonnegative, so
\[
\ker K_H^{\mathrm{glob}}
=\ker\overline{\mathcal L}_H\cap H^\perp.
\]
Since \(\overline{\mathcal L}_H(H)=0\), this kernel is nonzero exactly when there exists a conserved \(N\in\mathcal T_k\) outside \(\operatorname{span}\{H\}\). Thus global conservation in the stated sense is
equivalent to
\[
P_2(x):=\det K_{H(x)}^{\mathrm{glob}}=0.
\]
\ram{Since $\overline{\mathcal L}_H$ depends linearly on $H$, so does its
adjoint. Hence $\overline{\mathcal L}_H^\dagger\overline{\mathcal L}_H$
and $P_H$ both depend quadratically on $H$. It follows that
$P_2(x)=\det K^{\mathrm{glob}}_{H(x)}$ is real-analytic in $x$.}

\ram{At \(x_*\), neither type of conserved quantity exists, so \(P_1(x_*)\) and \(P_2(x_*)\) are both nonzero. Their zero sets therefore have Lebesgue measure zero by \cite{Mityagin}. The set of \(k\)-integrable parameters is the union of these two zero sets, which proves the theorem.}

\section{Circuits}

\subsection{Setup}\label{sec:circuit-setup}
We consider finite-depth quantum circuits (FDQC) on
$\bbZ^d$, invariant under translations by two lattice
spacings in each coordinate direction. Let $C:=\{0,1\}^d$.
The cells $j+C$, $j\in2\bbZ^d$, partition the lattice. \ram{As Figure 1 illustrates in one dimension, a translation by one site can exchange the two bond patterns, whereas a translation by two sites preserves each layer. In \(d\) dimensions the corresponding translation group is \(2\mathbb Z^d\).}
For every finite set $S\subset\bbZ^d$, \ram{we write \(\mathcal A_S\) for the space of all linear operators on \(\mathcal H_S\)}.  A gate on $S$ is a
unitary $G\in\mathcal A_S$, acting on local operators by
$\operatorname{Ad}_G(O):=GOG^\dagger$.
The space $\mathcal B_k$ remains the real vector space of
traceless Hermitian operators supported in $B_k$.

Consider a circuit \(U\) of depth \(k_1\). For each layer \(\ell=1,\ldots,k_1\), let \(s_\ell\in\{0,1\}^d\) denote its offset.
Set $A_\ell=C+s_\ell$ and choose a Hermitian gate generator
$g_\ell\in\mathcal A_{A_\ell}$. The $\ell$th layer acts by
\[
  \beta_\ell(O)
  := \left(\prod_j \operatorname{Ad}_{\tau_j(e^{i g_\ell})}\right)(O),
\]
where the product runs over all $j\in 2\bbZ^d$ for which the block
$j+A_\ell$ meets $\supp(O)$.
This product is finite, and its order is irrelevant
because the gates act on disjoint blocks.
The circuit $U$ has action
\[
\alpha_U:=\beta_{k_1}\circ\cdots\circ\beta_1.
\]
Since each layer repeats the same gate on all translates of
$A_\ell$ by $2\mathbb Z^d$, the circuit action satisfies
\[
\alpha_U(\tau_j(O))=\tau_j(\alpha_U(O))
\qquad (j\in 2\mathbb Z^d)
\]
for every local operator $O$.
\begin{figure}[t]
\centering
\resizebox{\columnwidth}{!}{%
\begin{tikzpicture}[x=.60cm,y=.72cm,font=\scriptsize,
  gate/.style={rounded corners=1.5pt,line width=.45pt}]
  \foreach \j in {0,...,7}{
    \draw[gray!55] (\j,0)--(\j,3.40);
    \fill (\j,0) circle (1.2pt);
    \node[below=3pt] at (\j,0) {$\j$};
  }
  \begin{scope}
    \clip (-.35,.65) rectangle (7.35,3.40);
    \foreach \y/\col in {1/blue,3/green}{
      \foreach \a in {0,2,4,6}{
        \draw[gate,draw=\col!70!black,fill=\col!12]
          ({\a-.13},{\y-.22}) rectangle ({\a+1.13},{\y+.22});
        \node at ({\a+.5},\y) {$e^{ig_{\y}}$};
      }
    }
    \foreach \a in {-1,1,3,5,7}
      \draw[gate,draw=red!70!black,fill=red!12]
        ({\a-.13},1.78) rectangle ({\a+1.13},2.22);
    \foreach \a in {1,3,5}
      \node at ({\a+.5},2) {$e^{ig_2}$};
  \end{scope}
  \foreach \y/\s in {1/0,2/1,3/0}{
    \node at (-.70,\y) {$\cdots$};
    \node at (7.70,\y) {$\cdots$};
    \node[anchor=west] at (8.05,\y) {$\beta_{\y},\ s_{\y}=\s$};
  }
  \draw[->] (-1.30,.55)--(-1.30,3.40);
  \node[rotate=90] at (-1.85,1.98)
    {$\alpha_U=\beta_3\circ\beta_2\circ\beta_1$};
  \draw[decorate,decoration={brace,mirror,amplitude=3pt}]
    (0,-.52)--(1,-.52) node[midway,below=5pt] {$C=\{0,1\}$};
  \draw[->] (3,-.68)--(5,-.68)
    node[midway,below=3pt] {$\tau_2$};
\end{tikzpicture}%
}
\caption{A three-layer circuit action on the infinite chain,
with alternating offsets and translation symmetry by two sites.}
\end{figure}
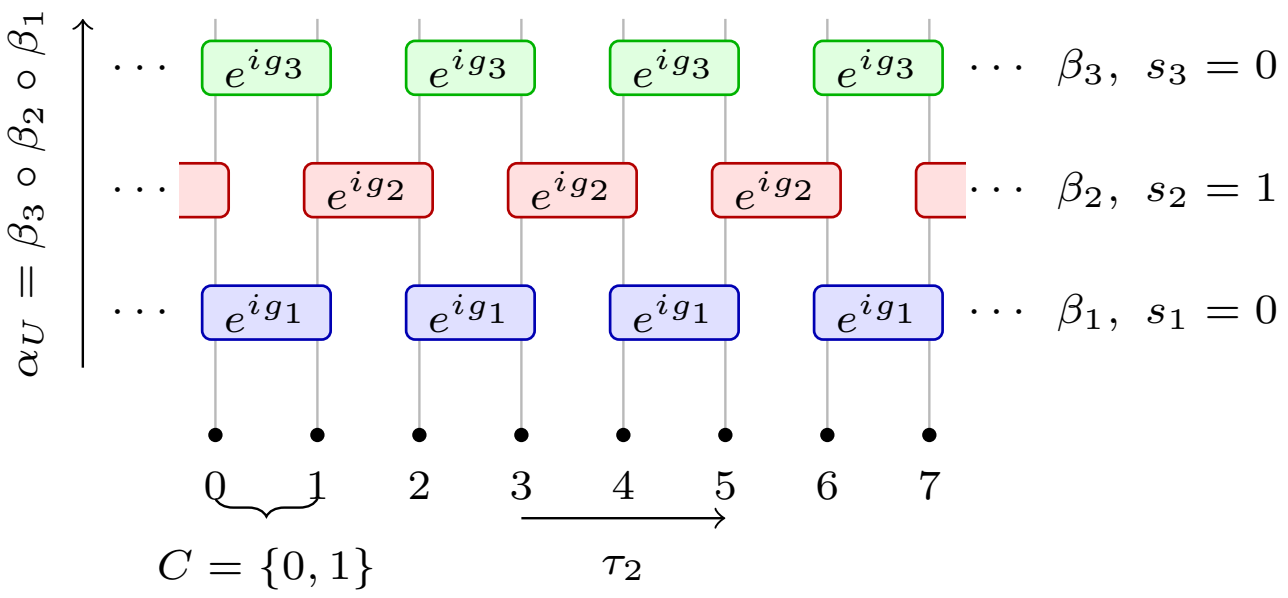

We say that a circuit has range at most $r$ if its action
satisfies
\[
\alpha_U(\mathcal B_k)\subseteq\mathcal B_{k+r}
\qquad\text{for every }k.
\]
Each gate in the construction above acts on a set of
Euclidean diameter $\sqrt d$. Consequently, a circuit of
depth $k_1$ has range at most
\[
r_0:=\lceil k_1\sqrt d\rceil.
\]
\ram{Let \(\mathcal O\subset\mathbb R^n\) be open and connected, and let \(U(x)\), \(x\in\mathcal O\), be a family of circuits of the above form. The depth and layer offsets may depend on \(x\). Write \(\alpha_x:=\alpha_{U(x)}\), and assume there is a common integer \(r\geq0\) such that
\[
\alpha_x(\mathcal B_k)\subseteq\mathcal B_{k+r}
\qquad\text{for every }x\in\mathcal O\text{ and every }k.
\]
}
Set
\[
q:=\lceil\sqrt d\rceil,
\qquad
\Lambda_r:=B_{q+r}.
\]
\ram{Since \(C\subseteq B_q\), the common range bound gives \(\alpha_x(\mathcal A_C)\subseteq\mathcal A_{\Lambda_r}\). Let \(W_x\colon\mathcal A_C\to\mathcal A_{\Lambda_r}\) denote the restriction of \(\alpha_x\) to \(\mathcal A_C\). We assume that, in fixed bases of these two operator spaces, the real and imaginary parts of every matrix entry of \(W_x\) are real-analytic functions of \(x\).} 

The rule $W_x$ uniquely determines the action $\alpha_x$
on all local operators. Indeed, the cells $j+C$,
$j\in2\bbZ^d$, partition $\mathbb Z^d$, and every local
operator is a finite sum of products of
single-cell operators. Since $\alpha_x$ preserves sums and
products, its action on each local operator is real-analytic
in $x$.

Define $\widehat{\caC}_k$ as $\caC_k$ in the Hamiltonian
case, but with translations restricted to $2\bbZ^d$, and set
\[
\widehat{\caT}_k:=\caB_k/\widehat{\caC}_k.
\]
{\color{black}The circuit action also defines a map on extensive observables:}
\[
\widehat\alpha_U:\widehat{\caT}_k
\longrightarrow\widehat{\caT}_{k+r},
\qquad
[A]\longmapsto[\alpha_U(A)].
\]
This is independent of the representative $A$.

\section{Result on Circuits}

We say that a circuit $U$ is $k$-integrable if either of
the following holds:
\begin{enumerate}
    \item (Local conserved quantity)
    There is a nonzero $O\in\caB_k$ such that
    $\alpha_U(O)=O$.

    \item (Global conserved quantity)
    There is a nonzero $N\in\widehat{\caT}_k$ such that
    $\widehat\alpha_U(N)=N$.
\end{enumerate}

\begin{theorem}\label{thm:circuits}
Let $k\in\bbN$, and let $\caO\subset\bbR^n$ be open
and connected. Consider a family of circuits $U(x)$,
$x\in\caO$, satisfying the assumptions of the setup.
If there is at least one $x_0\in\caO$ such that $U(x_0)$
is not $k$-integrable, then the set
\[
\{x\in\caO:U(x)\text{ is }k\text{-integrable}\}
\]
has Lebesgue measure zero.
\end{theorem}

\begin{corollary}\label{cor:circuits}
With the same setup as in Theorem~\ref{thm:circuits},
if there is an $x_0\in\caO$ such that $U(x_0)$ is not
$k$-integrable for any $k\in\bbN$, then the set of
$x\in\caO$ for which $U(x)$ is $k$-integrable for some
$k\in\bbN$ has Lebesgue measure zero.
\end{corollary}

This follows because a countable union of measure-zero
sets has measure zero.

\medskip
\medskip
\noindent\emph{Finite periodic circuits.}
\ram{For the finite-periodic statement, assume in addition that every \(U(x)\) has depth at most \(K\), and set \(r_0:=\lceil K\sqrt d\rceil\). For even \(L\), the layers of \(U(x)\) define a circuit \(U_L(x)\) on \(\mathbb T_L^d=(\mathbb Z/L\mathbb Z)^d\). Fix a support radius \(k\) and assume
\[
L>4\bigl(k+r_0\bigr).
\]}
{\color{black}At every layer, the support of an initially local observable in \(\mathcal B_k\) is contained in \(B_{k+r_0}\). The factor \(4\) ensures that the diameter of this ball is strictly smaller than \(L/2\). Hence all relative positions of sites in the ball can be recovered unambiguously from their positions on the periodic lattice. In particular, two local operator strings that are inequivalent under translations on the infinite lattice remain inequivalent on the periodic lattice.}
At these sizes, passing to the periodic lattice preserves
the conservation equations for local operators in $\caB_k$
and for sums of their translates by two lattice spacings.
Theorem~\ref{thm:circuits} therefore gives the same
almost-everywhere absence of these conserved quantities
for $U_L(x)$.
Under the assumptions of Corollary~\ref{cor:circuits},
for almost every $x$ this absence holds simultaneously
for every support radius $k$ and every even system size
$L$ satisfying the bound.

\section{Proof of Theorem~\ref{thm:circuits}}
We prove separately that the two items in the definition lead
to zero sets of real-analytic functions.

\medskip
\subsection*{First item (Local conserved quantity)}
As in Eq.~\eqref{def: scalar product one}, we use the scalar product \(\langle A\mid B\rangle=\omega(AB)\) on local observables. Define
\begin{equation}\label{eq:circuit-local-map}
\begin{aligned}
\caL_U &: \caB_k \longrightarrow \caB_{k+r},\\
\caL_U(O) &:= \alpha_U(O)-O,
\end{aligned}
\end{equation}
where $r$ is as in the setup. Since both spaces are
finite-dimensional real Hilbert spaces, $\caL_U$ admits
an adjoint $\caL_U^\dagger:\caB_{k+r}\to\caB_k$.
We consider
\begin{equation}\label{eq:circuit-local-K}
K_U:\caB_k\to\caB_k,
\qquad
K_U:=\caL_U^\dagger\caL_U.
\end{equation}
This operator is nonnegative and $\ker K_U=\ker\caL_U$.
Thus a nonzero local conserved quantity exists if and only
if $\det K_U=0$.

We set $P_1(x):=\det K_{U(x)}$. By the analyticity
established in the setup, $P_1$ is real-analytic.

\medskip
\subsection*{Second item (Global conserved quantity)}
\ram{As in the Hamiltonian proof, choose any positive-definite real inner products on \(\widehat{\mathcal T}_k\) and \(\widehat{\mathcal T}_{k+r}\), and define}
\begin{equation}\label{eq:circuit-global-map}
\begin{aligned}
\widehat{\caL}_U &: \widehat{\caT}_k
\longrightarrow \widehat{\caT}_{k+r},\\
\widehat{\caL}_U(N) &:= \widehat\alpha_U(N)-N.
\end{aligned}
\end{equation}
{\color{black}For each local observable \(A\), the difference \(\alpha_x(A)-A\) is real-analytic in \(x\), in the sense specified in the \hyperref[sec:circuit-setup]{circuit setup}. Applying the quotient map \(A\mapsto[A]\) preserves this property by linearity.}
As in the first item,
\[
P_2(x):=
\det\!\left(\widehat{\caL}_{U(x)}^\dagger\widehat{\caL}_{U(x)}\right)
\]
is real-analytic and vanishes exactly when a nonzero
global conserved quantity exists.

Since $U(x_0)$ is not $k$-integrable, both $P_1(x_0)$ and
$P_2(x_0)$ are nonzero. Their zero sets therefore have
measure zero by Ref.~\cite{Mityagin}.
The set of $k$-integrable parameters is their union,
which proves the claim.

\medskip
\noindent\emph{Example.}
Consider $d=1$, $D=2$, and define
\[
R=\frac{1}{\sqrt{2}}
\begin{pmatrix}
1&i\\
1&-i
\end{pmatrix},
\qquad
C=\operatorname{diag}(1,1,1,-1).
\]
Set
\[
\begin{aligned}
F&=\left(\prod_{j\in\bbZ} R_j\right)
   \left(\prod_{j\in\bbZ} C_{j,j+1}\right),\\
C_{\mathrm e}&=\prod_{j\in2\bbZ}C_{j,j+1}.
\end{aligned}
\]
The commuting bond gates in $F$ can be grouped into even
and odd layers. With $G=C(R\otimes R)C$, a direct
rearrangement of circuit actions gives
\begin{equation}\label{eq:circuit-witness}
\begin{aligned}
U&:=C_{\mathrm e}F^2C_{\mathrm e}\\
 &=\left(\prod_{j\ \mathrm{even}}G_{j,j+1}\right)
   \left(\prod_{j\ \mathrm{odd}}G_{j,j+1}\right).
\end{aligned}
\end{equation}
Thus $U$ is a two-layer circuit of the form considered above.

We first examine its local action on the infinite chain.
The identities
\[
\begin{aligned}
\alpha_F(X_j)&=-X_{j-1}Y_jX_{j+1},\\
\alpha_F(Z_j)&=X_j
\end{aligned}
\]
identify $\alpha_F$, up to Pauli signs, with the
fractal automaton in Eq.~(17) of
Ref.~\cite{GuetschowClifford}.
By Lemmas~II.15 and~A.2 of that reference, every nonidentity
finite Pauli product develops arbitrarily many nonidentity
factors under iterations of $\alpha_F^2$.

The action $\alpha_F^2$ permutes Pauli products up to signs,
and likewise their classes modulo translations by two
sites. {\color{black}A nonzero conserved local operator, or a nonzero
conserved extensive observable, would
therefore give a finite invariant collection of nonidentity
Pauli products or translation classes.} The number of
nonidentity factors would remain bounded, contradicting
the preceding growth property.

The action $\alpha_{C_{\mathrm e}}$ preserves finite support
and commutes with translations by two sites. It therefore
transfers both absence statements from $F^2$ to $U$.
Hence $U$ is not $k$-integrable for any $k\in\bbN$.

Thus any real-analytic family satisfying the setup and
containing this circuit meets the hypothesis of
Corollary~\ref{cor:circuits}. The set of parameters for which
$U(x)$ is $k$-integrable for some $k$ therefore has
Lebesgue measure zero.

\section{Conclusion}

{\color{black}We have shown that, in real-analytic families of translation-invariant spin Hamiltonians or quantum circuits, the absence of nontrivial conserved quantities at a single parameter value implies their absence at almost every parameter value. This allows us to leverage existing results on non-integrability to establish non-integrability for much larger classes of models.}

An open question is whether these results extend to quasilocal
charges. The density of such a charge can have terms reaching
arbitrarily far from a site, with contributions that decay with
distance. Removing the terms beyond any fixed radius can break
an exact conservation law. One way to approach this question is
to study how quickly the resulting conservation error can decrease
as the radius grows.

\par\medskip
\textbf{Acknowledgements.} W.D.R., A.H., and R.M.\ acknowledge
support from FWO and F.R.S.-FNRS through the CHEQS project
(G0H1122N, EOS~40007526) under the Excellence of Science (EOS)
programme. They also acknowledge support from KU Leuven through
its Runner-up Grant~iBOF/DOA/20/011 and internal grant~C14/21/086.
A.H.\ was supported by the ERC Consolidator Grant ProbQuant,
jointly with the Swiss State Secretariat for Education,
Research and Innovation.

\bibliographystyle{apsrev4-2}
\bibliography{References}

\end{document}